\documentclass[aps,prl,reprint,superscriptaddress,amsmath,10pt,amssymb,floatfix]{revtex4-2}
\usepackage{graphicx}
\usepackage{bm}
\usepackage[colorlinks=true,linkcolor=blue,citecolor=blue,urlcolor=blue]{hyperref}
\newcommand{\kB}{k_{\rm B}}
\newcommand{\Teff}{T_{\rm eff}}
\newcommand{\avg}[1]{\langle #1\rangle}

\begin{document}

\title{Bose-Einstein-like condensation of fuel-limited swimmers in random landscapes}

\author{Jonas Berx}
\affiliation{Niels Bohr Institute, University of Copenhagen, Blegdamsvej 17, 2100 Copenhagen \O, Denmark}

\author{Mathias S. Heltberg}
\affiliation{Niels Bohr Institute, University of Copenhagen, Blegdamsvej 17, 2100 Copenhagen \O, Denmark}

\date{\today}

\begin{abstract}
Active matter with a collective diffusivity that vanishes above a critical density can undergo a condensation transition in an external potential, formally akin to Bose-Einstein condensation. However, the physical origin of such diffusivity edges and their consequences in disordered landscapes remain poorly understood. Here, we show that a diffusivity edge emerges naturally from fuel conservation in catalytic swimmers powered by a shared fuel source: the active flux saturates when the local fuel supply is exhausted, forcing excess swimmers to stall and accumulate in a condensate at the global potential minimum. For a flat landscape, we derive the condensation phase boundary in the plane of fuel concentration and effective temperature in closed form. In a landscape with quenched disorder, we obtain the gas capacity exactly, revealing a random condensation threshold with a distinct fuel-scaling law. We further show that condensates exchange swimmers at a fuel-limited rate independent of their masses. Explicit particle simulations incorporating a dynamical fuel field confirm all predictions without fit parameters.
\end{abstract}

\maketitle

Collective aggregation is widespread in nonequilibrium systems, particularly in living matter, where persistent motion, heterogeneous transport and non-Gaussian fluctuations give rise to rich collective behaviour~\cite{tailleur2008,Put_2019}. One of such systems is active matter, where particles accumulate where they move slowly. When their speed also decreases with density, this feedback leads to motility-induced phase separation (MIPS)~\cite{tailleur2008,cates2015}, where the effective diffusivity of the system becomes negative~\cite{bose2024}. A different route to aggregation was proposed in Ref.~\cite{golestanian2019}: when the collective diffusivity vanishes above a critical density $\rho_c$ (a \emph{diffusivity edge}), particles in a confining potential undergo a condensation transition at its minimum, formally analogous to Bose-Einstein condensation (BEC) with an effective temperature $\Teff$~\cite{mahault2020,berx2023epl,Berx2024,bose2024}. For magnetic microswimmers, such an edge can arise when dipolar attraction cancels diffusion~\cite{Rupprecht2016,meng2021}, in which case the diffusivity becomes negative beyond the edge, signalling a spinodal-like instability. A fundamentally different Bose-type edge, where the active pressure saturates rather than decreases, has so far only been postulated instead of derived. Moreover, the resulting condensation has only been explored in smooth potentials, whereas active particles typically encounter disordered environments~\cite{chepizhko2013,reichhardt2014,morin2017,bhattacharjee2019}.

In this Letter, we show that a Bose-type diffusivity edge emerges naturally from fuel conservation, without imposing a density-dependent diffusivity or a saturation of the active flux. We consider catalytic swimmers whose propulsion is powered by the turnover of a shared, locally replenished fuel, such as Janus colloids that swim by self-diffusiophoresis in the products of a reaction on one hemisphere~\cite{golestanian2005,golestanian2007,howse2007}. Since each catalytic turnover produces a fixed propulsive displacement, the swimming speed is directly proportional to the turnover rate. Fuel conservation then imposes a fundamental constraint: a region cannot sustain more catalytic turnovers than its local fuel supply allows. Above a swimmer density $\rho_c$, the total active flux therefore saturates, and additional swimmers slow down those already present without increasing the collective flux. In a potential, the swimmers that the fuel cannot power stall at the global minimum. We will first establish the mechanism underlying the diffusivity edge, before examining its consequences in a flat landscape and, ultimately, in a quenched random landscape. 

\begin{figure*}[t]
\centering
\includegraphics[width=\textwidth]{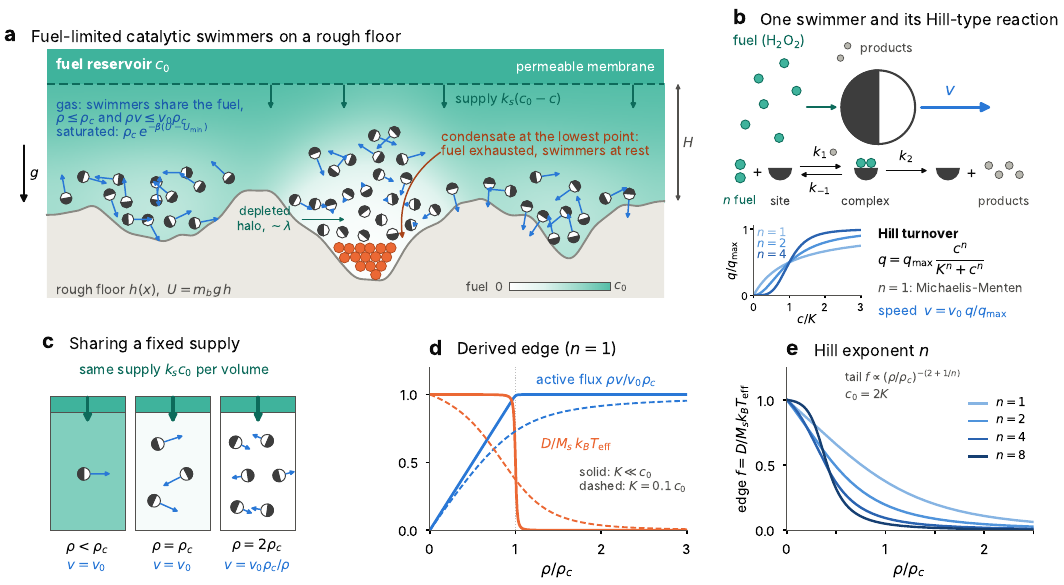}
\caption{Fuel-limited swimmers. {\bf(a)} Catalytic swimmers on a rough floor, $U=mgh(x)$, in a gap supplied with fuel from a reservoir at concentration $c_0$. Shading: fuel density. Arrows indicate swimmer speed. At the deepest point, swimmers in excess of the gas capacity exhaust the fuel and come to rest (orange), inside a depleted halo of size $\lambda$. {\bf(b)} Catalytic site that binds $n$ fuel molecules (drawn for $n=2$), which gives the Hill turnover, Eq.~\eqref{eq:hill}, and the speed $v=v_0q/q_{\max}$; inset: $q(c)$ for $n=1$, $2$, $4$. {\bf(c)} Swimmers that share a fixed supply swim at full speed up to $\rho_c$ and slow down as $v_0\rho_c/\rho$ beyond (zero-order uptake, $K\ll c_0$). {\bf(d)} Active flux and diffusivity edge, Eq.~\eqref{eq:edge}, for $n=1$, in the zero-order regime (solid) and for $K=0.1c_0$ (dashed). {\bf(e)} Diffusivity edge for $n=1$, $2$, $4$, $8$ at $c_0=2K$.}
\label{fig:setup}
\end{figure*}

\textit{Fuel-limited swimmers.}---Active swimmers move in a layer above a floor of height $h(\bm r)$, supplied with fuel from a reservoir at concentration $c_0$ [Fig.~\ref{fig:setup}(a)]. Fuel binds to catalytic sites on each swimmer and reacts [Fig.~\ref{fig:setup}(b)], with the Hill turnover
\begin{equation}
q(c)=q_{\max}\frac{c^n}{K^n+c^n}.
\label{eq:hill}
\end{equation}
For $n=1$, this is the Michaelis-Menten kinetics of, e.g., Pt-coated colloids in H$_2$O$_2$~\cite{howse2007,brown2014}. A Hill exponent $n>1$ describes cooperative uptake, as in switch-like biological and engineered motility~\cite{ahmad2021,chen2015,cluzel2000,yuan2013,liu2011,fu2012,bauerle2018}. A particle of radius $R$ whose catalytic hemisphere turns over fuel at a rate $\nu$ per area releases products that drive a phoretic slip flow along its surface, and swims at speed $v=\mu_p\nu/4D_p$, with $\mu_p$ the phoretic mobility and $D_p$ the diffusivity of the products~\cite{golestanian2005,golestanian2007}. With $q=2\pi R^2\nu$, the speed is proportional to the turnover, $v=v_0q/q_{\max}$, and for Pt-polystyrene colloids it follows the Michaelis-Menten law of $q$ with $K\approx0.1\%$ H$_2$O$_2$~\cite{howse2007}. Since the products relax over $R^2/D_p$, much faster than the swimmer reorients, $v$ follows the local turnover instantaneously~\cite{golestanian2007}. The fuel distribution obeys
\begin{equation}
\partial_t c=D_c\nabla^2c+k_s(c_0-c)-\rho\,q(c),
\label{eq:fuel}
\end{equation}
with $\rho$ the swimmer density and $k_s$ the resupply rate. A fuel molecule diffuses over the length $\lambda=(D_c/k_s)^{1/2}$ before the supply replaces it. For swimmers on the floor of a gap of height $H$ supplied from above, the fuel at the floor obeys Eq.~\eqref{eq:fuel} on scales larger than $H$, with $\rho$ the density per area divided by $H$, $k_s=D/H^2$ and $D_c=D/3$, where $D$ is the diffusivity of the fuel, so that $\lambda=H/\sqrt3$ (End Matter). On larger scales, consumption balances supply locally, i.e., $k_s(c_0-c)=\rho q$, and since each turnover adds the same amount of swimming, the active flux is fixed by the fuel deficit,
\begin{equation}
\rho v=v_0\rho_c(1-c/c_0)\le v_0\rho_c,\qquad\rho_c=k_sc_0/q_{\max}.
\label{eq:bound}
\end{equation}
This bound holds for any uptake kinetics, including a turnover limited by diffusion of fuel to a single colloid~\cite{golestanian2007}: a region cannot power more swimming than it can supply, however many swimmers share it. At $\rho_c$, swimmers at full speed consume the fuel exactly as fast as it arrives, and $1/\rho_c$ is the \emph{supply volume}, i.e., the volume whose fuel supply powers one swimmer [Fig.~\ref{fig:setup}(c)].

For run-and-tumble or active Brownian swimmers with reorientation rate $\alpha$ in $d$ dimensions and single-particle mobility $M_s$, the coarse-grained flux in a potential $U$ is $\bm J=-(v/d\alpha)\nabla(\rho v)-M_s\rho\nabla U$~\cite{tailleur2008}, so the collective diffusivity is $D(\rho)=v\,\partial_\rho(\rho v)/d\alpha$. For zero-order uptake, i.e., $K\ll c_0$, $\rho v=v_0\min(\rho,\rho_c)$, and $D$ drops from $v_0^2/d\alpha$ to zero at $\rho_c$. This is the step edge of Ref.~\cite{golestanian2019}, with $\kB\Teff=k_BT_0 \equiv v_0^2/d\alpha M_s$. For $\kappa=K/c_0>0$, the edge is smooth,
\begin{equation}
D/M_s=\kB\Teff f(\rho/\rho_c;\kappa,n),
\label{eq:edge}
\end{equation}
with $f$ given in the End Matter and with the effective temperature $\kB\Teff=v_*^2/d\alpha M_s = T_0/(1+\kappa^n)^2$ set by the speed $v_*=v_0/(1+\kappa^n)$ of dilute swimmers. At high density, $f\propto(\rho/\rho_c)^{-(2+1/n)}$, and cooperativity makes the edge steeper [Fig.~\ref{fig:setup}(e)]. In all cases, $\rho v$ saturates instead of decreasing [Fig.~\ref{fig:setup}(d)]: a swimmer that enters a fuel-depleted region shares the fuel of the others. The active pressure $\Pi=\int(D/M_s)\,d\rho$ thus saturates without the instability of MIPS, which requires $\partial_\rho(\rho v)<0$. Swimmers that have exhausted their fuel sit exactly at this threshold. Conversely, a basal consumption $\epsilon q_{\max}$ that does not propel makes $\rho v$ \emph{decrease} above $\rho_c$, with $f=-\epsilon(\rho_c/\rho-\epsilon)/(1-\epsilon)^2$, and the edge becomes a spinodal along which dense regions compact at rates of order $\epsilon$ (End Matter). Note that our results are valid in mean field but do not go beyond. To include fluctuations, one could make the flux $\bm J$ random, as was done in detail in Ref.~\cite{bose2024}.

\begin{figure}[t]
\centering
\includegraphics[width=\columnwidth]{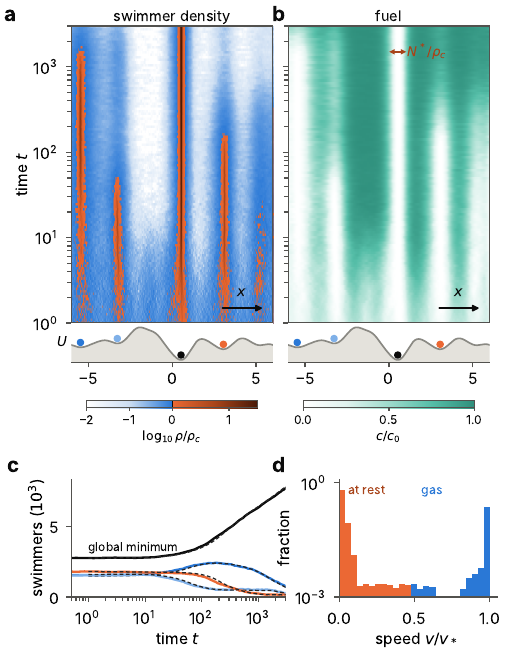}
\caption{Swimmer and fuel simulation kymographs in a random landscape ($n=1$, $K=10^{-3}c_0$, $N\approx7N^*$, uniform initial state). {\bf(a)} Swimmer density and {\bf(b)} fuel concentration as functions of position and time, above the landscape (below kymographs). Condensates (orange colour) form in fuel-depleted basins and drain into the global minimum. Orange arrow: fuel-depleted length $N^*/\rho_c$ of the deepest basin. {\bf(c)} Swimmers in the basins marked by dots: simulation (solid) and mean-field theory (dashed). {\bf(d)} Distribution of speeds at $t=3000$.}
\label{fig:kymo}
\end{figure}

\textit{Saturation and condensation.}---In a potential, e.g., $U=mgh(\bm r)$ for swimmers of buoyant mass $m$ on the floor, the swimmers form a gas of density $\rho=z\,e^{-\beta U}$ with $\beta=1/\kB\Teff$ and fugacity $z$. Since the gas cannot be denser than $\rho_c$, $z$ cannot exceed $\rho_c e^{\beta U_{\min}}$, just as the chemical potential of an ideal Bose gas cannot exceed its ground-state energy. At this bound, the gas saturates at the global minimum and holds its maximal number of swimmers, the gas capacity
\begin{equation}
N^*=\rho_c\int d^dr\,e^{-\beta(U-U_{\min})},
\label{eq:Nstar}
\end{equation}
in any landscape (step edge; for $\kappa>0$, a saturated profile replaces the Boltzmann factor [Supplemental Material~\cite{SM}]). As for the excited states of a Bose gas, this capacity is finite, and further swimmers must occupy the lowest state: they reach the bottom, find no fuel and stall [Fig.~\ref{fig:kymo}]. They form a condensate, while the gas around it keeps swimming at full speed. The condensate adds neither to the active pressure $\Pi$ nor to the active flux, just as the zero-momentum state of a Bose gas carries no pressure. Integrating Eq.~\eqref{eq:fuel} over a steady state indeed gives the exact fuel deficit $\int d^dr\,(1-c/c_0)=N\avg v/v_0\rho_c$, which stops growing with $N$ above the threshold [arrow in Fig.~\ref{fig:kymo}(b)]. The distribution of speeds splits into a peak at $v_*$ and a peak at $v\approx0$ [Fig.~\ref{fig:kymo}(d)], which holds the fraction $\phi_c=1-N^*/N$: the analogue of the zero-momentum peak of a Bose gas, measurable by particle tracking. Equation~\eqref{eq:Nstar} is thus the condensation condition of a trapped Bose gas, with the supply volume $1/\rho_c$ in place of the thermal de Broglie volume $\lambda_T^d$. Unlike $\lambda_T$, however, $1/\rho_c$ does not depend on the effective temperature: $\Teff$ only sets how far the gas spreads in the potential, not the density at which it saturates. Let us now consider two exactly solvable choices of potential.

\begin{figure}[t]
\centering
\includegraphics[width=\columnwidth]{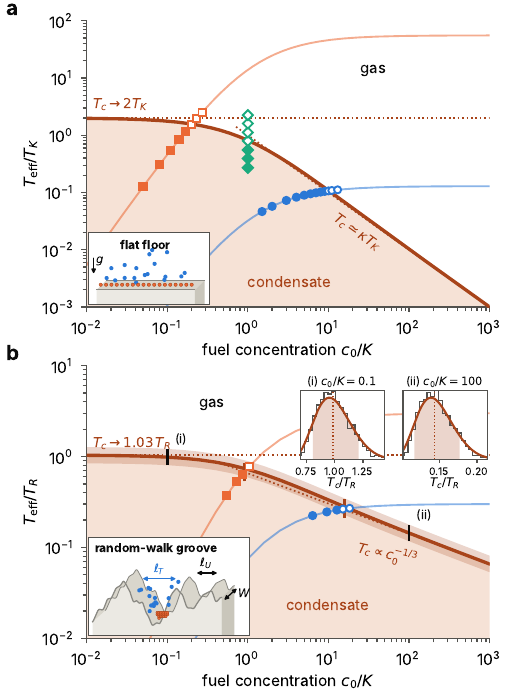}
\caption{Phase diagrams for $n=1$. {\bf(a)} Flat floor: condensation line, Eq.~\eqref{eq:Tc}, and its limits $2T_K$ and $\kappa T_K$ (dotted). Coloured lines: paths at fixed motility as the fuel varies. Symbols: particle simulations in $U=F|x|$ ($A=2/F$) along these paths and at fixed fuel with varying tumbling rate (filled: condensate). {\bf(b)} Random-walk groove: median condensation line (solid), 10--90\% range of samples (band) and limits (dotted), from Eq.~\eqref{eq:groove} and the exact law of $\zeta$. Coloured lines: paths with $T_0/T_R=0.3$ and $3$; symbols: two-dimensional simulations on one groove (filled: condensate); ticks: threshold of this groove. Top insets: distribution of $T_c/T_R$ over samples at (i) and (ii): exact law (line, 10--90\% shaded) and direct sampling of $3\times10^3$ random-walk floors (histogram). Bottom insets: the floors; groove of width $W$ with features on the scale $\ell_U$ and gas within $\ell_T$ of the minimum.}
\label{fig:phase}
\end{figure}

\textit{Sedimentation on a flat floor.}---For a flat, horizontal floor of area $\mathcal A$, $U=mgz$, and the volume within an energy $\varepsilon = U - U_{\rm min}$ of the minimum is $A\varepsilon$, with $A=\mathcal A/mg$. The one-dimensional potential $U=F|x|$ has the same property, with $A=2/F$, and we use it in the simulations. The fuel enters twice, through $\rho_c\propto c_0$ and through the speed, $\Teff=T_0/(1+\kappa^n)^2$ with $\kB T_0=v_0^2/d\alpha M_s$. By hydrostatic balance, $\nabla\Pi=-\rho\nabla U$, the capacity is the saturated pressure, $N^*=A\Pi_\infty$, which gives~\cite{SM}
\begin{equation}
N^*=A\rho_c\kB T_0\,g_n(\kappa),\qquad g_n(\kappa)=\int_0^1\frac{u^ndu}{\kappa^n+u^n}.
\label{eq:Nphase}
\end{equation}
with $\rho_K=\kappa\rho_c=k_sK/q_{\max}$, which does not depend on the fuel. Varying $\Teff$ through the reorientation rate at fixed $c_0$, the swimmers condense below
\begin{equation}
T_c=T_K\frac{\kappa}{(1+\kappa^n)^2g_n(\kappa)},\qquad\kB T_K=\frac{N}{A\rho_K}.
\label{eq:Tc}
\end{equation}
This is shown in Fig.~\ref{fig:phase}(a). On the degeneracy branch, $\kappa\ll1$, $T_c\simeq\kappa T_K$ for every $n$, i.e., $\rho_c\kB T_c=N/A$: more fuel requires colder swimmers to condense. Conversely, on the cooling branch, $\kappa\gg1$, $T_c\simeq(n+1)T_K\kappa^{1-n}$: fuel mainly enters through $\Teff\propto c_0^{2n}$, and reducing it condenses the swimmers by cooling them, as in a Bose gas. Since $N^*$ increases with $c_0$, every suspension of fixed motility condenses when the fuel is reduced, at a unique $c_0^*$ (coloured paths). Simulations of run-and-tumble swimmers coupled to Eq.~\eqref{eq:fuel} confirm Eq.~\eqref{eq:Tc} without fit parameters~\cite{SM}, on both branches and at fixed fuel with a varying tumbling rate [Fig.~\ref{fig:phase}(a)].

\begin{figure}[t]
\centering
\includegraphics[width=\columnwidth]{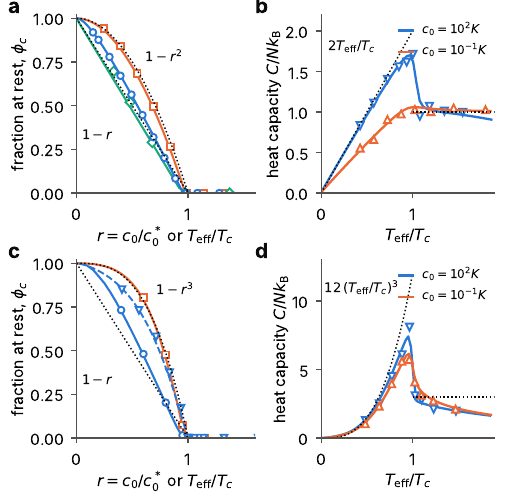}
\caption{BEC-like thermodynamics ($n=1$). {\bf(a)} Fraction of swimmers at rest along the three paths of Fig.~\ref{fig:phase}(a), as a function of $c_0/c_0^*$ (circles, squares) or $\Teff/T_c$ (diamonds): simulations, theory with the residual noise (lines) and the ideal laws $1-r$ and $1-r^2$ (dotted). {\bf(b)} Heat capacity in $U=F|x|$ at fixed fuel, $c_0=10^2K$ and $10^{-1}K$: finite differences of $\avg U$ between simulations (symbols), mean-field theory (lines) and the zero-order law, $2\Teff/T_c$ below $T_c$ and $1$ above (dotted). {\bf(c, d)} The same on the groove of Fig.~\ref{fig:phase}(b): paths A and B (circles, squares), fixed fuel (triangles; in c only $c_0=10^2K$, dashed), theory of this groove (lines) and ideal laws for $d_{\rm eff}=6$ (dotted).}
\label{fig:thermo}
\end{figure}

Above the threshold, added swimmers join the condensate. The fuel turnover, which is proportional to the active flux $N\avg v$, and the potential energy $\avg U-NU_{\min}$ both stop growing at $N=N^*$. The condensate thus carries no active motion, no fuel turnover and no excess potential energy. The fuel plays the role of the temperature: for zero-order uptake, $\phi_c=1-c_0/c_0^*$ in every potential, whereas at fixed fuel, $\phi_c=1-(\Teff/T_c)^{d_{\rm eff}/2}$ for a trap of effective dimension $d_{\rm eff}$, and the simulations follow both laws [Fig.~\ref{fig:thermo}(a)]. At fixed fuel, the heat capacity $C=\partial\avg U/\partial\kB\Teff$ jumps at $T_c$, as for a Bose gas in a trap [Fig.~\ref{fig:thermo}(b)]. For zero-order uptake, $\avg U=Nd_{\rm eff}\kB\Teff/2$ in the gas and $\avg U=N^*\avg\varepsilon\propto\Teff^{d_{\rm eff}/2+1}$ below $T_c$, with $\avg\varepsilon$ the mean energy of a swimmer in the saturated gas, so that $C/N\kB$ drops from $(d_{\rm eff}/2)(d_{\rm eff}/2+1)$ to $d_{\rm eff}/2$, i.e., from $2$ to $1$ for $d_{\rm eff}=2$. For $c_0\lesssim K$, the smooth edge makes the gas near the minimum nonideal above $T_c$, and the jump becomes a kink.

\textit{Disordered landscapes.}---On a rough landscape, hydrostatic balance in the vertical direction fixes the number of swimmers per area above each point to $\Pi/mg$, so that
\begin{equation}
N^*=\frac{1}{mg}\int d^{d-1}r\,\Pi_{\rm sat}\big(mg[h(\bm r)-h_{\min}]\big),
\label{eq:column}
\end{equation}
with $\Pi_{\rm sat}(U)$ the pressure of the saturated gas at the energy $U$ above the minimum and $\Pi_{\rm sat}(0)=\Pi_\infty$~\cite{SM}. This holds for gentle slopes and $\lambda\ll\ell_U$, the scale of the floor features [Fig.~\ref{fig:phase}(b), inset].

Consider now for simplicity a groove of width $W$ in $d=3$ whose depth performs a random walk~\cite{sinai1982,bouchaud1990}, $\avg{[h(x)-h(x')]^2}=\sigma_h|x-x'|$. Seen from its global minimum, a random walk consists of two independent three-dimensional Bessel processes, one on each side~\cite{williams1974}. Equation~\eqref{eq:column} then gives exactly
\begin{equation}
N^*=\frac{W\rho_c\delta_{\rm eff}^3}{\sigma_h}\,\zeta,\qquad\delta_{\rm eff}=\frac{\kB\Teff}{mg},
\label{eq:groove}
\end{equation}
where $\zeta$ is a random number with moment generating function $\avg{e^{-s\zeta}}=I_0(\sqrt{8s})^{-2}$ for zero-order uptake~\cite{SM}. The phase boundary, $T_c=T_R(\kappa/\zeta)^{1/3}$ with $\kB T_R=mg(N\sigma_h/W\rho_K)^{1/3}$, is therefore random [Fig.~\ref{fig:phase}(b), insets]. Disorder changes the scaling as well: the degeneracy branch becomes $T_c\propto c_0^{-1/3}$ instead of $1/c_0$, because a colder gas uses less of the floor, whereas the cooling branch survives, with $T_c\to1.03\,T_R$ for $n=1$. Two-dimensional simulations of swimmers sedimenting above one such groove, with gravity, a reflecting floor and an explicit fuel field, find the condensate at the threshold predicted for this groove on both paths [Fig.~\ref{fig:phase}(b)]. Since the law of $\zeta$ does not depend on $\Teff$, the groove is on average a trap with $d_{\rm eff}=6$: $\phi_c=1-(\Teff/T_c)^3$ at fixed fuel, and $C/N\kB$ jumps from $12$ to $3$ for zero-order uptake on an infinite domain. On the simulated groove, smoothed on a scale comparable to $\ell_T$ at $T_c$ and of finite depth, the theory gives a smaller jump, from $7.4$ to $2.5$, in agreement with simulations [Fig.~\ref{fig:thermo}(c,d)].

\textit{Mass-independent exchange.}---The global minimum also controls the dynamics [Fig.~\ref{fig:kymo}]. From a uniform state, the swimmers fall into local basins, and every basin that receives more swimmers than it can hold as gas forms its own condensate. A condensate emits swimmers only through the saturated gas at its edge, whose density is fixed at $\rho_c$ by the fuel supply, not by its mass. Between condensates at $x_1$ and $x_2$, the gas therefore carries the current
\begin{equation}
J_{12}=D_s\rho_cz_{\rm e}\frac{e^{\beta U(x_1)}-e^{\beta U(x_2)}}{\int_{x_1}^{x_2}e^{\beta U(x)}dx},
\label{eq:J12}
\end{equation}
with $D_s=M_s\kB\Teff$ and $z_{\rm e}(\kappa)\simeq1$~\cite{SM}, independent of both masses. Each metastable condensate thus shrinks linearly in time and drains into the global minimum. Condensates thus behave as sites of a zero-range process with a constant hopping rate~\cite{evans2005}.

\textit{Coarsening.}---The quenched disordered landscape is a random walk in energy, $\avg{[U(x)-U(x')]^2}=\sigma_U|x-x'|$, with $\sigma_U=(mg)^2\sigma_h$ and $\ell_T=(\kB\Teff)^2/\sigma_U$. By the time $t$, the gas has crossed all barriers lower than $\Gamma=\kB\Teff\ln(t/t_*)$, with $t_*$ a microscopic time, and the landscape decomposes into valleys that are equilibrated internally, of mean length $\avg\ell=2\Gamma^2/\sigma_U$~\cite{sinai1982,flm1998}. On the logarithmic time axis of Fig.~\ref{fig:kymo}(a), the condensates therefore vanish in order of increasing barrier height, and the swimmers collect in the global minimum [Fig.~\ref{fig:kymo}(c)]. Each valley collects the swimmers of its basin, $\bar n\ell$ for $\bar n$ swimmers per length in the $x$-direction, while its bottom keeps the capacity $N^*=n_c\ell_T\zeta$ in the gas, with $n_c=\rho_c$ in one dimension and $W\rho_c\delta_{\rm eff}$ on the groove. Since lengths and capacities are independent, once every valley holds a condensate, zero-order swimmers have
\begin{equation}
\phi_c=1-\frac{\avg{N^*}}{\bar n\avg\ell}=1-\Big[\frac{\ln t_c}{\ln(t/t_*)}\Big]^2,\qquad\ln t_c=\Big(\frac{2n_c}{\bar n}\Big)^{1/2}.
\label{eq:coarsening}
\end{equation}
This is the BEC law of a trap with $d_{\rm eff}=4$, with $\ln(t/t_*)$ in the place of $1/\Teff$: waiting thus has a similar effect as cooling, condensing the swimmers. 

\textit{Summary.}---Swimmers that are propelled by a shared, resupplied fuel condense through a transition similar to BEC. Fuel conservation bounds their active flux, which produces a diffusivity edge of the Bose type for any uptake kinetics if all consumption propels. In random landscapes, the global minimum controls the gas capacity, and for a random-walk floor its exact statistics make the threshold random and change its scaling with the fuel. Condensates exchange swimmers at a fuel-limited rate independent of their masses, so that they drain linearly into the global minimum, and in random-walk landscapes the condensate grows by the BEC law with $\ln t$ as the inverse temperature. The supply volume plays the role of the thermal de Broglie volume without depending on the temperature, such that reducing the fuel condenses the swimmers either by lowering the supply per swimmer or by cooling them.

Experimentally, we envision Pt-coated Janus colloids sedimenting in H$_2$O$_2$~\cite{howse2007,theurkauff2012} to be able to test the model. The local theory requires $a\ll\rho_c^{-1/d}\ll\lambda\ll\ell_U$, with $a$ the swimmer size, and $\delta_{\rm eff}\ll H$. For the colloids of Ref.~\cite{howse2007}, $a=1.6\,\mu$m and $q_{\max}\approx2\times10^{11}\,$s$^{-1}$. If supplied across a gap $H=100\,\mu$m from $1\%$ H$_2$O$_2$, they have $\rho_c^{-1/2}\approx 9\,\mu$m, $\lambda\approx60\,\mu$m and $\rho_c\lambda^2\approx40$, and floors patterned on $\ell_U\gtrsim300\,\mu$m meet these conditions.

\textit{Acknowledgments.} JB and MSH acknowledges Novo-Nordisk Foundation grant no.~NNF23OC0085907. MSH acknowledges the ERC Horizon Grant number 101221324 (PHOSCIL).

\textit{Data availability.}—The data and software that support the findings of this article are available from the authors upon reasonable request.

\bibliography{refs}

\section*{End Matter}

\textit{Local fuel balance.}---On scales larger than $\lambda$, fuel diffusion drops out of Eq.~\eqref{eq:fuel}, and in a steady state the supply balances the uptake, $k_s(c_0-c)=\rho q(c)$. With $y=c/c_0$, $\kappa=K/c_0$ and $s=\rho/\rho_c$, where $\rho_c=k_sc_0/q_{\max}$, this reads
\begin{equation}
(1-y)(\kappa^n+y^n)=s\,y^n .
\label{eq:EMbalance}
\end{equation}
For $\kappa>0$, the left side divided by $y^n$ decreases from $+\infty$ at $y=0$ to $0$ at $y=1$, so that $y(s)$ is unique and decreases from $y(0)=1$ to $0$ as $s\to\infty$. With $v=v_0q/q_{\max}=v_0y^n/(\kappa^n+y^n)$, Eq.~(\ref{eq:EMbalance}) gives
\begin{equation}
v=v_0(1-y)/s,\qquad \rho v=v_0\rho_c(1-y),
\label{eq:EMspeed}
\end{equation}
i.e., the bound~\eqref{eq:bound}; dilute swimmers have $v_*=v_0/(1+\kappa^n)$.

\textit{Edge function.}---The flux $J=-(v/d\alpha)\nabla(\rho v)-M_s\rho\nabla U$ gives $D=v\,\partial_\rho(\rho v)/d\alpha$. With $\partial_\rho(\rho v)=-v_0y'(s)$ from Eq.~(\ref{eq:EMspeed}) and $k_{\rm B}T_{\rm eff}=v_*^2/d\alpha M_s$,
\begin{equation}
f(s)=\frac{D}{M_sk_{\rm B}T_{\rm eff}}=(1+\kappa^n)^2\,\frac{y-1}{s}\,y'.
\label{eq:EMfdef}
\end{equation}
Differentiating Eq.~(\ref{eq:EMbalance}) with respect to $s$ and eliminating $s$ gives $y'=-y^{n+1}/[y(\kappa^n+y^n)+n(1-y)\kappa^n]$, and with $(1-y)/s=y^n/(\kappa^n+y^n)$, Eq.~\eqref{eq:EMfdef} becomes
\begin{equation}
f(s)=\frac{(1+\kappa^n)^2\,y^{2n+1}}{(\kappa^n+y^n)\big[y(\kappa^n+y^n)+n(1-y)\kappa^n\big]}.
\label{eq:EMf}
\end{equation}
For $s\to0$, $y\to1$ and thus $f\to1$. For $\kappa\to0$, $y=1-s$ for $s<1$ and $y=0$ for $s>1$, so that $f=\Theta(1-s)$: the step edge. At high density, $y\simeq\kappa s^{-1/n}$ and the square bracket tends to $n\kappa^n$, so that $f\simeq(1+\kappa^n)^2\kappa\,s^{-\gamma}/n$ with $\gamma=2+1/n$. 

For $n=1$, Eq.~(\ref{eq:EMbalance}) is the quadratic $y^2+(s+\kappa-1)y=\kappa$, so that $y=(1-s-\kappa+R)/2$ with $R=[(s+\kappa-1)^2+4\kappa]^{1/2}=2y+s+\kappa-1$. The quadratic then reads $yR=y^2+\kappa$, and Eq.~(\ref{eq:EMf}) reduces to $f=(1+\kappa)^2y^2/(\kappa+y)R$.

\textit{Chemical potential and pressure.}---With $\psi'(s)=f/s$ where $\psi\simeq\ln s$ for $s\to0$, the flux can be written as $J=-M_s\rho\nabla(k_{\rm B}T_{\rm eff}\psi+U)$, and a zero-flux state has $\psi+\beta U={\rm const}$. Since $d\Pi=\rho k_{\rm B}T_{\rm eff}\,d\psi$, the pressure $\Pi=\int_0^\rho(D/M_s)\,d\rho'$ obeys $\nabla\Pi=-\rho\nabla U$. Changing variables to $y$, Eq.~(\ref{eq:EMfdef}) gives $f\,ds=-(1+\kappa^n)^2[(1-y)/s]\,dy$, and eliminating $s$ with Eq.~(\ref{eq:EMbalance}),
\begin{align}
d\psi&=-\frac{(1+\kappa^n)^2y^{2n}}{(\kappa^n+y^n)^2(1-y)}\,dy,\nonumber\\
\frac{\Pi}{\rho_ck_{\rm B}T_{\rm eff}}&=(1+\kappa^n)^2\int_y^1\frac{u^n\,du}{\kappa^n+u^n}.
\label{eq:EMpsiPi}
\end{align}
Both integrands are finite at $y=0$, so that, as $\rho\to\infty$, $\psi$ saturates at $\ln z_{\rm e}\equiv\psi(y=0)$, and $\Pi$ at $\Pi_\infty=\rho_ck_{\rm B}T_0g_n(\kappa)$, since $(1+\kappa^n)^2T_{\rm eff}=T_0$. A zero-flux gas thus has $\psi+\beta U\le\ln z_{\rm e}+\beta U_{\min}$, which bounds its number of swimmers by the capacity (SM). Next to a condensate at position $x_i$, the constant is $\ln z_{\rm e}+\beta U(x_i)$, so that in the dilute gas nearby, where $\psi\simeq\ln s$, $\rho e^{\beta U}=\rho_cz_{\rm e}e^{\beta U(x_i)}$, whatever the mass of the condensate [Eq.~\eqref{eq:J12}].

For $n=1$, partial fractions give $d\psi/dy=-1/(1-y)+\kappa(2+\kappa)/(\kappa+y)-\kappa^2(1+\kappa)/(\kappa+y)^2$, and with $s\simeq(1+\kappa)(1-y)$ for $y\to1$,
\begin{equation*}
\psi=\ln[(1+\kappa)(1-y)]+\kappa(2+\kappa)\ln\frac{\kappa+y}{1+\kappa}+\frac{\kappa^2(1+\kappa)}{\kappa+y}-\kappa^2.
\end{equation*}
At $y=0$, this and Eq.~(\ref{eq:EMpsiPi}) then yield
\begin{align}
z_{\rm e}&=(1+\kappa)e^{\kappa}\Big(\frac{\kappa}{1+\kappa}\Big)^{\kappa(\kappa+2)},\nonumber\\
\frac{\Pi_\infty}{\rho_ck_{\rm B}T_{\rm eff}}&=(1+\kappa)^2\Big[1-\kappa\ln\Big(1+\frac1\kappa\Big)\Big].
\label{eq:EMze}
\end{align}
For $\kappa\to0$, $\ln z_{\rm e}\simeq2\kappa\ln\kappa$ ($z_{\rm e}=0.99$ at $\kappa=10^{-3}$, as in Fig.~\ref{fig:kymo}) and $g_1\to1$. Conversely, for $\kappa\to\infty$, $z_{\rm e}\simeq\kappa e^{-3/2}$ and $g_1\simeq1/2\kappa$.

\textit{Fuel in a gap.}---In a gap $0<z<H$ with $c=c_0$ at $z=H$, the fuel crosses the gap within $H^2/D$, before a swimmer crosses $\lambda$, and obeys $\nabla^2c=0$. Swimmers with a density $\rho_A$ per area of floor, within $\delta_{\rm eff}\ll H$ of it, take up $\rho_Aq$ per area. This defines the flux into the floor: $D\partial_zc=\rho_Aq$ at $z=0$. We decompose the uptake into Fourier modes along the floor, $\rho_Aq=\sum_{\bm k}\sigma_{\bm k}e^{i\bm k\cdot\bm r}$, with amplitudes $\sigma_{\bm k}$. Mode $\bm k$ adds $\delta c_{\bm k}(z)e^{i\bm k\cdot\bm r}$, with $\delta c_{\bm k}''=k^2\delta c_{\bm k}$, $\delta c_{\bm k}(H)=0$ and $D\delta c_{\bm k}'(0)=\sigma_{\bm k}$, so that $\delta c_{\bm k}\propto\sinh[k(H-z)]$ and
\begin{equation}
\delta c_{\bm k}(0)=-\frac{\tanh kH}{Dk}\,\sigma_{\bm k}.
\label{eq:EMgap}
\end{equation}
Since $kH/\tanh kH=1+(kH)^2/3-(kH)^4/45+\mathcal{O}(k^6 H^6)$, we can write $(D/H)[1+(kH)^2/3]\,\delta c_{\bm k}(0)\simeq-\sigma_{\bm k}$. With $k^2\to-\nabla^2$, we find that 
\begin{equation}
    (DH/3)\nabla^2c+(D/H)(c_0-c)-\rho_Aq=0,
\end{equation}
up to a relative error $(kH)^4/45$. Divided by $H$, this is Eq.~\eqref{eq:fuel} in steady state with $D_c=D/3$, $k_s=D/H^2$ and $\rho=\rho_A/H$, so that $\lambda=H/\sqrt3$ and the edge lies at $H\rho_c=Dc_0/Hq_{\max}$ swimmers per area.

\textit{Conditions on the diffusivity edge mechanism.}---The saturation of $\rho v$ and $\Pi$ requires (i) that all fuel turnover propels and (ii) that the swimmers do not drift towards depleted regions. If a part $\epsilon q_{\max}$ of the turnover does not propel, the speed is $v=v_0(q-\epsilon q_{\max})/[(1-\epsilon)q_{\max}]$. For zero-order uptake, $v=v_0$ below the edge. Above it, $q=k_sc_0/\rho=q_{\max}/s$, so that $\rho v=v_0\rho_c(1-\epsilon s)/(1-\epsilon)$ decreases and vanishes at $s=1/\epsilon$. Then $f=v\,\partial_s(\rho v)/v_0^2\rho_c=-\epsilon(1/s-\epsilon)/(1-\epsilon)^2<0$ for $1<s<1/\epsilon$, and a mode $e^{ikx+\omega t}$ of a uniform state $\bar s$ grows at $\omega=-Dk^2\simeq\epsilon D_sk^2/\bar s$: the edge becomes a spinodal, and condensation is Bose-like only on times shorter than $1/\epsilon D_sk^2$. 

A drift velocity $\chi\nabla c$ adds a term $-\chi\rho\,\partial_\rho c$ to $D$. For zero-order uptake, $c=c_0(1-s)$ below the edge and $c=0$ above it, so that $f=1+\tilde\chi s$ for $s<1$ and $f=0$ for $s>1$, with $\tilde\chi=\chi c_0/M_sk_{\rm B}T_{\rm eff}$. A drift up the gradient, $\tilde\chi>0$, keeps the edge; a drift down the gradient with $\tilde\chi<-1$ makes $f<0$ below $\rho_c$, an instability that preempts condensation. For $\kappa>0$, $c\simeq c_0\kappa s^{-1/n}$ still decreases above the edge, and $\tilde\chi>0$ adds a tail $\tilde\chi\kappa s^{-1/n}/n$ to $f$, so that $\ln z_{\rm e}-\psi\simeq\tilde\chi\kappa s^{-1/n}$, the saturated density diverges as $\rho_c(\tilde\chi\kappa/\beta\varepsilon)^n$, and the capacity is finite only for $d_{\rm eff}>2n$.

\end{document}


\title{Supplemental Material for ``Bose-Einstein-like condensation of fuel-limited swimmers in random landscapes''}
\author{Jonas Berx}
\affiliation{Niels Bohr Institute, University of Copenhagen, Blegdamsvej 17, 2100 Copenhagen \O, Denmark}
\author{Mathias S. Heltberg}
\affiliation{Niels Bohr Institute, University of Copenhagen, Blegdamsvej 17, 2100 Copenhagen \O, Denmark}
\date{\today}
\maketitle

\renewcommand{\theequation}{S\arabic{equation}}
\setcounter{equation}{0}

\section{Gas capacity and condensation in a general potential}

\paragraph{Saturated gas profile.}
The steady current is $\bm J=-(D/M_s)\bm\nabla\rho-\rho\bm\nabla U$. With $s=\rho/\rho_c$, $D/M_s=\kB\Teff f(s)$, and $\beta=(\kB\Teff)^{-1}$, the zero-current condition becomes
\begin{equation}
 \bm\nabla\!\left[\psi(s)+\beta U\right]=0,
 \qquad \psi'(s)=\frac{f(s)}{s},\quad \psi(s)\underset{s\to0}{\sim}\ln s.
 \label{eq:Spsi}
\end{equation}
For finite $\kappa$, the edge function has an integrable high-density tail $f(s)\simeq \frac{\kappa (1+\kappa^n)^2}{n} s^{-\gamma}$, where $\gamma=2+1/n$. Consequently $\psi$ approaches a finite upper limit $\ln z_{\rm e}$ as $s\to\infty$. At the onset of condensation the constant in Eq.~\eqref{eq:Spsi} reaches $\ln z_{\rm e}+\beta U_{\min}$, fixing the saturated gas profile to
\begin{align}
 \rho_{\sat}(\bm r)&=\rho_c S_{\sat}\!\left(\beta[U(\bm r)-U_{\min}]\right),\nonumber\\
 S_{\sat}(u)&=\psi^{-1}(\ln z_{\rm e}-u),\nonumber\\
 N^*&=\rho_c\int\dd^dr\,S_{\sat}\!\left(\beta[U-U_{\min}]\right).
 \label{eq:Scapacity}
\end{align}
For the step edge, $\psi=\ln s$ and $S_{\sat}(u)=\ee^{-u}$, recovering the Boltzmann capacity in the main text. The capacity remains finite although $\rho_{\sat}$ diverges at the minimum. Indeed,
\begin{align}
 u&=\ln z_{\rm e}-\psi(s)=\int_s^\infty\frac{f(s')}{s'}\dd s'
 \simeq\frac{A}{\gamma}s^{-\gamma},\nonumber\\
 S_{\sat}(u)&\simeq\left(\frac{A}{\gamma u}\right)^{1/\gamma}.
 \label{eq:Sasymptote}
\end{align}
If the volume below excess energy $\varepsilon=U-U_{\min}$ scales as $m(\varepsilon)\propto\varepsilon^{d_{\rm eff}/2}$, its density of states is $m'(\varepsilon)\propto\varepsilon^{d_{\rm eff}/2-1}$. The possibly singular part of $N^*$ therefore behaves as
\begin{equation}
 N^*\sim\int_0\dd\varepsilon\,
 \varepsilon^{d_{\rm eff}/2-1-1/\gamma},
 \label{eq:Sconvergence}
\end{equation}
which converges when $\gamma d_{\rm eff}>2$, or $d_{\rm eff}>2n/(2n+1)$. Since this lower bound is smaller than one for $n>0$, the capacity is finite for physical traps with $d_{\rm eff}\geq1$.

\paragraph{Flat landscape: capacity and phase boundary.}
For a flat landscape under gravity, or the one-dimensional trap $U=F|x|$, the volume below energy $\varepsilon$ is $m(\varepsilon)=A\varepsilon$, with $A=\mathcal A/(mg)$ or $A=2/F$, respectively. Defining the active pressure by
\begin{equation}
    \label{eq:active_pressure}
    \Pi(\rho)=\int_0^\rho\frac{D(\rho')}{M_s}\dd\rho' = \rho_c k_B \Teff \int_0^s f(s')\mathrm{d}s,
\end{equation}
the zero-current equation gives hydrostatic balance $\dd\Pi=-\rho\dd U$. Along the saturated profile,
\begin{equation}
 \int_{U_{\min}}^\infty\rho(U)\dd U
 =-\int_{\Pi_\infty}^{0}\dd\Pi=\Pi_\infty,
 \qquad N^*=A\Pi_\infty.
 \label{eq:SPiCapacity}
\end{equation}
Using the pressure integral obtained from the last equality of Eq.~\eqref{eq:active_pressure},
\begin{equation}
 \Pi_\infty=\rho_c\kB\Teff(1+\kappa^n)^2
 \int_0^1\frac{u^n}{\kappa^n+u^n}\dd u
 =\rho_c\kB T_0 g_n(\kappa),
 \label{eq:SPiinfty}
\end{equation}
where $g_n(\kappa)=\int_0^1u^n(\kappa^n+u^n)^{-1}\dd u$ and $\kB T_0=v_0^2/(d\alpha M_s)$. Thus $N^*=A\rho_c\kB T_0g_n(\kappa)$. At fixed particle number, the BEC threshold is defined by $N=N^*$; using $\rho_c=\rho_K/\kappa$, $\rho_K=k_sK/q_{\max}$, and $T_0=(1+\kappa^n)^2T_c$ gives
\begin{equation}
 T_c=T_K\frac{\kappa}{(1+\kappa^n)^2g_n(\kappa)},
 \qquad \kB T_K=\frac{N}{A\rho_K}.
 \label{eq:STc}
\end{equation}
For $\kappa\ll1$, $g_n\to1$ and $T_c\simeq\kappa T_K$. For $\kappa\gg1$, $g_n\simeq\kappa^{-n}/(n+1)$, yielding $T_c\simeq(n+1)T_K\kappa^{1-n}$.

\paragraph{Condensate fraction and heat capacity.}
For zero-order uptake, $S_{\sat}(u)=\ee^{-u}$. If the trap volume satisfies $m(\varepsilon)=A_\nu\varepsilon^\nu$, with $\nu=d_{\rm eff}/2$, changing variables to $u=\beta\varepsilon$ in Eq.~\eqref{eq:Scapacity} gives $N^*\propto\Teff^\nu$. At fixed fuel this implies $N^*/N=(\Teff/T_c)^\nu$ and $\phi_c=1-(\Teff/T_c)^\nu$. For a gas particle,
\begin{equation}
 \avg{\varepsilon}=\frac{\int_0^\infty\varepsilon^\nu\ee^{-\beta\varepsilon}\dd\varepsilon}
 {\int_0^\infty\varepsilon^{\nu-1}\ee^{-\beta\varepsilon}\dd\varepsilon}
 =\frac{\Gamma(\nu+1)}{\Gamma(\nu)}\beta^{-1}
 =\nu\kB\Teff.
 \label{eq:Smeanenergy}
\end{equation}
Above $T_c$, all $N$ particles are in the gas, so $\avg U-N U_{\min}=N\nu\kB\Teff$ and $C/(Nk_B)=\nu$. Below $T_c$, only $N^*=N(\Teff/T_c)^\nu$ particles contribute excess energy, giving
\begin{equation}
    \frac{C}{Nk_B} = \begin{cases}
        \nu(\nu+1)\left(\frac{\Teff}{T_c}\right)^\nu
        & \Teff<T_c,\nonumber\\
        \nu &\Teff>T_c.
    \end{cases}
    \label{eq:Sheatcapacityideal}
\end{equation}
For $d_{\rm eff}=2$ (flat landscape), the heat capacity thus drops from $2$ to $1$ at the transition.

\section{Quenched disorder and random-walk landscapes}

\paragraph{Column density above a rough landscape.}
For a gently sloping landscape $z=h(\bm r)$, with $|\bm\nabla h|\ll1$ and feature scale $\ell_U\gg\lambda$, vertical hydrostatic balance reads $\partial_z\Pi=-mg\rho$. At saturation, Eq.~\eqref{eq:Spsi} fixes the density above every horizontal position to $\rho_c S_{\sat}(\beta mg[z-h_{\min}])$. Its column integral is
\begin{align}
 \int_{h(\bm r)}^\infty\rho(\bm r,z)\dd z
 &=\frac{\rho_c\kB\Teff}{mg}
 \int\limits_{\beta mg[h(\bm r)-h_{\min}]}^\infty S_{\sat}(u)\dd u = \frac{\Pi_{\sat}(mg[h(\bm r)-h_{\min}])}{mg},
 \label{eq:Scolumnlocal}
\end{align}
where $\Pi_{\sat}(U)=\rho_c\kB\Teff\,\widetilde\Pi(\beta U)$ and
$\widetilde\Pi(u)=\int_u^\infty S_{\sat}(u')\dd u'$. In particular, $\Pi_{\sat}(0)=\Pi_\infty$. Integrating the column over the landscape gives the capacity used in the main text,
\begin{equation}
 N^*=\frac{1}{mg}\int\dd^{d-1}r\,
 \Pi_{\sat}\!\left(mg[h(\bm r)-h_{\min}]\right).
 \label{eq:Scolumn}
\end{equation}
For zero-order uptake, $S_{\sat}(u)=\widetilde\Pi(u)=\ee^{-u}$.

\paragraph{Random-walk scaling and the random capacity.}
For a groove of width $W$ in three dimensions, let the height follow a Brownian walk, $\avg{[h(x)-h(x')]^2}=\sigma_h|x-x'|$, and define the sedimentation length $\delta_{\rm eff}=\kB\Teff/(mg)$ and $\ell_T=\delta_{\rm eff}^2/\sigma_h$. With $t=(x-x_{\min})/\ell_T$,
\begin{equation}
 B(t)=\frac{h(x_{\min}+t\ell_T)-h_{\min}}{\delta_{\rm eff}},
 \qquad \avg{[B(t)-B(t')]^2}=|t-t'|.
 \label{eq:SBrownian}
\end{equation}
Thus $B$ is a two-sided standard Brownian path viewed from its global minimum. Substitution into Eq.~\eqref{eq:Scolumn}, using $\dd x=\ell_T\dd t$, yields
\begin{equation}
 N^*=\frac{W\rho_c\delta_{\rm eff}^3}{\sigma_h}\,\zeta,
 \qquad \text{with} \qquad \zeta=\int_{-\infty}^{\infty}\widetilde\Pi(B(t))\dd t.
 \label{eq:Sgroovecapacity}
\end{equation}
Williams' path decomposition states that the two branches away from the global minimum are independent three-dimensional Bessel ($\BES(3)$) processes $R_t^+$ and $R_t^-$, started at zero~\cite{williams1974}. Introducing their $r$-level local times $L_r^\pm=\int_0^\infty\delta(R_t^\pm-r)\dd t$ gives
\begin{equation}
 \zeta=\sum_{\pm}\int_0^\infty\widetilde\Pi(R_t^\pm)\dd t
 =\int_0^\infty\widetilde\Pi(r)[L_r^++L_r^-]\dd r.
 \label{eq:SzetaLocalTime}
\end{equation}
For completeness, the radial transition density of $R_t=|\bm W_t|$ is
$p_t(r)=\sqrt{2/\pi}\,r^2t^{-3/2}\ee^{-r^2/(2t)}$; integrating
$\avg{L_r^\pm}=\int_0^\infty p_t(r)\dd t$ gives $2r$. Hence
\begin{equation}
 \avg\zeta=4\int_0^\infty r\widetilde\Pi(r)\dd r,
 \label{eq:SzetaMean}
\end{equation}
so $\avg\zeta=4$ for $\widetilde\Pi(r)=\ee^{-r}$.

\paragraph{Exact law for zero-order uptake.}
By the second Ray--Knight theorem, each local-time profile $L_r^\pm$ is a dimension-two squared-Bessel process in the level variable $r$~\cite{ray1963,knight1963}, i.e.,
\begin{equation}
 \dd L_r=2\dd r+2\sqrt{L_r}\dd W_r,\qquad L_0=0.
 \label{eq:SBESQ}
\end{equation}
For one branch define $F(r,y)=\mathbb E[\exp(-s\int_r^\infty\widetilde\Pi(u)L_u\dd u)\mid L_r=y]$. The Feynman--Kac construction gives the equation with generator $2\partial_y+2y\partial_y^2$, 
\begin{equation}
 \partial_rF+2\partial_yF+2y\partial_y^2F-s\widetilde\Pi(r)yF=0,
 \qquad F(\infty,y)=1.
 \label{eq:SFeynmanKac}
\end{equation}
The ansatz $F=\exp[a(r)+b(r)y]$ gives $a'=-2b$ and $b'+2b^2=s\widetilde\Pi(r)$. Setting $b=\varphi'/(2\varphi)$ linearises the Riccati equation:
\begin{equation}
 \varphi''(r)=2s\widetilde\Pi(r)\varphi(r),\quad
 \varphi(\infty)=1,\quad\varphi'(\infty)=0.
 \label{eq:SphiODE}
\end{equation}
Because $L_0=0$, one branch contributes $F(0,0)=\varphi(0)^{-1}$; independence of the two branches therefore gives
\begin{equation}
 \mathbb E[\ee^{-s\zeta}]=\varphi(0)^{-2}.
 \label{eq:SLaplace}
\end{equation}
For $\widetilde\Pi(r)=\ee^{-r}$, the substitution $z=\sqrt{8s}\,\ee^{-r/2}$ reduces Eq.~\eqref{eq:SphiODE} to the modified Bessel equation of order zero. The solution satisfying the boundary conditions is $\varphi(r)=I_0(\sqrt{8s}\,\ee^{-r/2})$, and hence the moment generating function is
\begin{equation}
 \mathbb E[\ee^{-s\zeta}]=I_0(\sqrt{8s})^{-2}
 =1-4s+10s^2+O(s^3).
 \label{eq:SBesselLaw}
\end{equation}
Matching the expansion to the Laplace transform gives $\avg\zeta=4$ and $\var(\zeta)=4$. For finite $\kappa$, Eqs.~\eqref{eq:SphiODE}--\eqref{eq:SLaplace} remain valid with the corresponding suitable $\widetilde\Pi$, and the distribution is obtained by numerical inversion.

\paragraph{Groove phase boundary and effective dimension.}
Using $\rho_c=\rho_K/\kappa$ in Eq.~\eqref{eq:Sgroovecapacity} and imposing $N^*=N$ at $T_c$ gives
\begin{equation}
 T_c=T_R\left(\frac{\kappa}{\zeta}\right)^{1/3},
 \qquad \kB T_R=mg\left(\frac{N\sigma_h}{W\rho_K}\right)^{1/3}.
 \label{eq:STcGroove}
\end{equation}
For $\kappa\ll1$, the law of $\zeta$ is independent of fuel and $T_c\propto\kappa^{1/3}$. For $n=1$ and $\kappa\gg1$, at fixed $s/\kappa$ the fuel balance gives $s/\kappa\simeq(1-y)/y$. The large-$\kappa$ chemical potential then gives $u=\ln z_{\rm e}-\psi(y)\simeq-\ln(1-y)-y-y^2/2$, so $\dd u=y^2(1-y)^{-1}\dd y$. Since $s\simeq\kappa(1-y)/y$, the saturated pressure profile becomes
$\widetilde\Pi(r)\simeq\kappa\int_{y(r)}^1[(1-y)/y]\,[y^2/(1-y)]\dd y
=\kappa[1-y(r)^2]/2\equiv\kappa\widetilde\Pi_0(r)$.
Thus $\zeta\simeq\kappa\zeta_\infty$ and $T_c/T_R\to\zeta_\infty^{-1/3}$, independent of fuel. The strict asymptotic median is $\operatorname{med}(\zeta_\infty)\simeq0.8943$, or $T_c\simeq1.04T_R$; finite-$\kappa$ values near the end of the plotted branch give approximately $1.03T_R$. Since $\zeta$ is independent of $\Teff$ for zero-order uptake, $N^*\propto\delta_{\rm eff}^3\propto\Teff^3$, corresponding to $d_{\rm eff}=6$ and $\phi_c=1-(\Teff/T_c)^3$. The ideal heat-capacity limits are therefore $C/(Nk_B)=12$ below and $3$ above $T_c$.

\paragraph{Heat capacity of a smoothed finite-depth landscape.}
The finite groove used in the simulations is not the infinite Brownian limit. For an arbitrary landscape $h(x)$ in the zero-order regime, set $\Delta h=h-h_{\min}$, $\tilde h=\beta mg\Delta h$, and define
\begin{equation}
 I_k(\beta)=\int\dd x\,\tilde h(x)^k\ee^{-\tilde h(x)},\qquad
 \beta I_k'(\beta)=kI_k-I_{k+1}.
 \label{eq:SIdefs}
\end{equation}
The saturated gas capacity and its excess potential energy are
\begin{align}
 N^*(\beta)&=\frac{W\rho_c}{mg}\,\beta^{-1}I_0,\label{eq:SNstarFinite}\\
 E_{\rm ex}&=\avg U-Nmg h_{\min}
 =\frac{W\rho_c}{mg}\,\beta^{-2}\ee^{-u_0}(I_0+I_1),
 \label{eq:SEfinite}
\end{align}
where $u_0=0$ below $T_c$ and $\ee^{-u_0}=N/N^*$ above it. Differentiating with $C=\partial E_{\rm ex}/\partial(k_BT_{\rm eff})$ gives
\begin{align}
 \frac{C_+}{Nk_B}&=1+\var_w(\tilde h),\nonumber\\
 \frac{C_-}{Nk_B}&=\frac{N^*}{N}\left(2+2\frac{I_1}{I_0}+\frac{I_2}{I_0}\right),
 \label{eq:SfiniteC}
\end{align}
where $\langle\!\langle\cdot\rangle\!\rangle$ and $\var_w$ denote the mean and variance with weight $w(x)\propto\ee^{-\tilde h(x)}$. At the transition,
\begin{equation}
 \left.\frac{C_-}{Nk_B}\right|_{T_c^-}
 =\left.\frac{C_+}{Nk_B}\right|_{T_c^+}
 +\left(1+\langle\!\langle\tilde h\rangle\!\rangle\right)^2.
 \label{eq:SfiniteJump}
\end{equation}
Thus the jump depends on the squared mean dimensionless landscape height, whereas $C_+$ depends on its variance. An unsmoothed infinite walk has level occupation $L(r)=4r$ and gives $C_-=12$, $C_+=3$; a smooth parabolic minimum has $L(r)\propto r^{-1/2}$ and gives $3.75$ and $1.5$, respectively. For the finite simulated groove, smoothing rounds the cusp and finite depth truncates large $r$. One possible interpolation is
$r(x)=[(x/\ell_T)^2+r_s^4]^{1/4}-r_s$, which has $L(r)\propto r^{-1/2}$ for $r\ll r_s$ and $L(r)\propto r$ for $r\gg r_s$. With $r_s=1$ and cutoff $r_{\max}=6$, it gives $\langle\!\langle\tilde h\rangle\!\rangle=1.24$, $\var_w=1.44$, and hence $C_-/(Nk_B)=7.45$ and $C_+/(Nk_B)=2.44$, consistent with the theory curve's $7.4\to2.5$ jump.

\clearpage
\section{Mass-independent exchange and logarithmic coarsening}

\paragraph{Exchange current between condensates.}
In the dilute gas between two condensates, $D\simeq D_s=M_s\kB\Teff$ and the quasi-stationary current is spatially constant:
\begin{equation}
 J=-D_s\partial_x\rho-M_s\rho\partial_xU
 =-D_s\ee^{-\beta U}\partial_x(\rho\ee^{\beta U}).
 \label{eq:SJdiff}
\end{equation}
Integrating between condensate edges $x_1$ and $x_2$ yields
\begin{equation}
 \frac{J}{D_s}\int_{x_1}^{x_2}\ee^{\beta U(x)}\dd x
 =\rho(x_1)\ee^{\beta U(x_1)}-\rho(x_2)\ee^{\beta U(x_2)}.
 \label{eq:SJintegral}
\end{equation}
To fix the boundary values, define the activity $a(x)=\exp[\psi(\rho/\rho_c)+\beta U(x)]$. The full current can be written $J=-\rho(\beta a)^{-1}\partial_xa$. Across the dense edge layer, $\partial_x\ln a=-\beta J/\rho\simeq0$, so $a$ remains at its saturated value $z_{\rm e}\ee^{\beta U(x_i)}$. On entering the dilute gas, $\psi\simeq\ln(\rho/\rho_c)$; therefore $\rho\ee^{\beta U}\to\rho_cz_{\rm e}\ee^{\beta U(x_i)}$. Substitution in Eq.~\eqref{eq:SJintegral} gives
\begin{equation}
 J_{12}=D_s\rho_cz_{\rm e}
 \frac{\ee^{\beta U(x_1)}-\ee^{\beta U(x_2)}}
 {\int_{x_1}^{x_2}\ee^{\beta U(x)}\dd x}.
 \label{eq:SJ12}
\end{equation}
The current is independent of either condensate mass; if $U(x_1)>U(x_2)$, the higher-energy condensate loses mass at a constant rate while both condensates persist.

\paragraph{Logarithmic coarsening.}
For a random-walk energy landscape, $\avg{[U(x)-U(x')]^2}=\sigma_U|x-x'|$. At time $t$, barriers below the Arrhenius scale $\Gamma(t)=\kB\Teff\ln(t/t_*)$ have equilibrated. The mean first-passage distance for a Brownian drawup or drawdown of height $\Gamma$ is $\Gamma^2/\sigma_U$: applying It\^o's formula to $U^2$ up to the first hitting time gives $\Gamma^2=\sigma_U\avg{T_\Gamma}$. A valley contains one drawdown and one drawup, so $\avg\ell=\frac{2\Gamma^2}{\sigma_U}$.
A valley containing $\bar n\avg\ell$ swimmers retains a gas capacity $N^*=n_c\ell_T\zeta$, where $\ell_T=(\kB\Teff)^2/\sigma_U$ and $n_c$ is the capacity per thermal length (for a groove, $n_c=W\rho_c\delta_{\rm eff}$). Since $\avg\zeta=4$, the mean condensate fraction once each valley has condensed is
\begin{align}
 \phi_c&=1-\frac{4n_c\ell_T}{\bar n\avg\ell}
 =1-\frac{2n_c}{\bar n[\ln(t/t_*)]^2}\nonumber\\
 &=1-\left[\frac{\ln t_c}{\ln(t/t_*)}\right]^2,
 \qquad \ln t_c=\sqrt{\frac{2n_c}{\bar n}}.
 \label{eq:Scoarsening}
\end{align}
This is the BEC condensate-fraction law with $\ln(t/t_*)$ replacing inverse temperature.

\clearpage
\section{Simulation methods and parameters}

\paragraph{One-dimensional run-and-tumble simulations.}
Swimmers move on a line with orientation $\sigma=\pm1$, reversing sign with probability $\gamma_t\Delta t$ per step. Their Euler--Maruyama update is
\begin{align}
 x(t+\Delta t)&=x(t)+\left[\sigma v_0\frac{c(x,t)}{K+c(x,t)}-M_sU'(x)\right]\Delta t\nonumber+\sqrt{2D_t\Delta t}\,\xi.
 \label{eq:Supdate1D}
\end{align}
where $\xi$ is a unit normal variate and the grid-resolved fuel concentration is interpolated to the swimmer position. At every step, swimmer positions are deposited on the fuel grid and Eq.~(2) of the main text is advanced implicitly using this density. Unless stated otherwise, fixed parameters are $v_0=1$, $\gamma_t=10$, $M_s=1$, $k_s=100$, $c_0=1$, $K=10^{-3}$, $\rho_c=1000$, $\lambda=0.15$, $\Delta t=2\times10^{-3}$, and $D_t=0.01M_s\kB\Teff$. All runs use Hill exponent $n=1$.

The random landscape in Fig.~2 in the main text is a periodic random walk on $|x|<6$, smoothed over $0.35$, with energy range $6\kB T_0$; this kymograph run starts from a uniform swimmer distribution with $N\simeq7N^*$. To measure the basin-dissolution rate, a separate run records basin populations once per time unit and the rate is fitted over $400\leq t\leq1200$. 

The one-dimensional phase-boundary and thermodynamic simulations use $U=F|x|$, $K=1$, and $\rho_c=\rho_Kc_0$; initial conditions are the zero-current profiles of the theory. The parameters for the different simulations are given in Tbl.~\ref{tab:params1d}.

\begin{table}[htp]
\caption{Parameters of the one-dimensional simulations in $U=F|x|$. Along the paths, $c_0$ varies at fixed $\gamma_t$; in the other runs, $c_0$ is fixed and $\gamma_t$ varies over the given range. In all runs, $M_s=1$, $K=1$, $k_s=100$, $\Delta t=2\times10^{-3}$ and $D_t=0.01M_sk_{\rm B}T_{\rm eff}$.}
\label{tab:params1d}
\begin{ruledtabular}
\begin{tabular}{lcccccccc}
run & $v_0$ & $\gamma_t$ & $\rho_K$ & $F$ & $N$ & $\lambda$ & $\Delta x$ & $L$\\
\hline
path 1, $c_0$ varied [Figs.~3(a), 4(a), circles] & 1.1 & 10 & 50 & 0.0153 & 3000 & 0.05 & 0.0125 & 40\\
path 2, $c_0$ varied [Figs.~3(a), 4(a), squares] & 6 & 10 & 500 & 0.01273 & 2500 & 0.03 & 0.01 & 60\\
$c_0=K$ [Figs.~3(a), 4(a), diamonds] & 1.1 & 2.5--20 & 800 & 0.0153 & 2800 & 0.05 & 0.0125 & 40\\
$c_0=10^2K$ [Fig.~4(b)] & 1.1 & 6.4--28.9 & 5.4 & 0.0153 & 4000 & 0.05 & 0.0125 & 80\\
$c_0=10^{-1}K$ [Fig.~4(b)] & 6 & 5.3--28.7 & 3077 & 0.01273 & 4000 & 0.03 & 0.01 & 60\\
\end{tabular}
\end{ruledtabular}
\end{table}

For the heat-capacity runs the plotted quantity is obtained from finite differences of the mean potential energy with respect to $\kB\Teff$.

\paragraph{Two-dimensional groove simulations.}
Swimmers move in the vertical plane, $0<x<L$ and $h(x)<z<z_1$, above a one-dimensional random-walk landscape with $\sigma_h=1$, smoothed over $w=0.3$. They reorient with probability $\alpha\Delta t$ per step, sediment under the force $mg$ with mobility $M_s$, and are reflected specularly about the local tangent of the landscape; the side walls and the boundary at $z_1$ reflect. The fuel field is integrated on a square grid of spacing $\lambda/4$ above the landscape, with resupply rate $k_s=300$. Table~\ref{tab:params2d} lists the parameters; in all groove simulations, $\rho_c\lambda^2\ge10$. Runs start from the predicted state, and the fraction at rest and the mean potential energy are averaged over the second half of each run.

\begin{table}[htp]
\caption{Parameters of the two-dimensional simulations above the groove. Along paths A and B, $c_0$ varies at fixed $\alpha=50$; in the fixed-fuel runs, $\alpha$ varies over the given range. In all runs, $M_s=1$, $K=1$, $\sigma_h=1$, $w=0.3$, $k_s=300$, grid spacing $\lambda/4$, $\Delta t=10^{-3}$ and $D_t=0.01M_sk_{\rm B}T_{\rm eff}$.}
\label{tab:params2d}
\begin{ruledtabular}
\begin{tabular}{lcccccccc}
run & $v_0$ & $\alpha$ & $mg$ & $\rho_K$ & $N$ & $\lambda$ & $L\times z_1$ & duration\\
\hline
path A [Figs.~3(b), 4(c), circles] & 2.13 & 50 & 0.0389 & 300 & 16338 & 0.08 & $30\times8$ & 80\\
path B  [Figs.~3(b), 4(c), squares] & 3.5 & 50 & 0.03 & 3000 & 7012 & 0.08 & $36\times10$ & 80\\
$c_0=10^2K$ [Figs.~4(c,d), triangles] & 2.97 & 31.8--121.5 & 0.12 & 30 & 4881 & 0.16 & $36\times10$ & 60\\
$c_0=10^{-1}K$ [Fig.~4(d)] & 32.6 & 32.2--122.7 & 0.12 & $3\times10^4$ & 17863 & 0.16 & $36\times10$ & 60\\
\end{tabular}
\end{ruledtabular}
\end{table}

\paragraph{Discrete-time active diffusivity used in the mean-field comparison.}
The 1D orientation reverses with probability $p=\gamma_t\Delta t$, so its step-to-step correlation is $\mathbb E[\sigma_j\sigma_k]=(1-2p)^{|j-k|}$. For $N$ steps, $x_N^{\rm act}=v_0\Delta t\sum_{k=0}^{N-1}\sigma_k$, and in the long-time limit
\begin{align}
 \operatorname{var}(x_N^{\rm act})
 &\simeq N(v_0\Delta t)^2\left[1+2\sum_{m=1}^\infty(1-2p)^m\right]\nonumber=N(v_0\Delta t)^2\frac{1-p}{p}.
\end{align}
The corresponding diffusivity is therefore
\begin{equation}
 D_{\rm act}=\lim_{N\to\infty}\frac{\operatorname{var}(x_N^{\rm act})}{2N\Delta t}
 =\frac{v_0^2(1-\gamma_t\Delta t)}{2\gamma_t}.
 \label{eq:SDact}
\end{equation}
In the continuum limit this approaches $v_0^2/(2\gamma_t)$, equivalent to $v_0^2/(d\alpha)$ with $d=1$ and $\alpha=2\gamma_t$. The mean-field comparison includes this discrete-time correction and the translational noise $D_t$; no fit parameter is introduced.

\bibliographystyle{apsrev4-2}
\bibliography{refs}